\documentclass[twocolumn]{aastex631}

\newcommand{\lsim }{{\lower0.8ex\hbox{$\buildrel <\over\sim$}}}
\newcommand{\gsim }{{\lower0.8ex\hbox{$\buildrel >\over\sim$}}}
\newcommand{\Msun}{\ifmmode {M_{\odot}}\else${M_{\odot}}$\fi}
\newcommand{\Lsun}{\ifmmode {L_{\odot}}\else${L_{\odot}}$\fi}
\newcommand{\Rsun}{\ifmmode {R_{\odot}}\else${R_{\odot}}$\fi}

\shorttitle{Hercules X-1}
\shortauthors{Panurach et al.}

\begin{document}

\title{Unveiling the Extreme Radio Variability of Neutron Star X-ray Binary Hercules X-1}

\correspondingauthor{Teresa Panurach}
\email{teresa.panurach.ctr@us.navy.mil}
\author[0000-0001-8424-2848]{Teresa Panurach}
\affiliation{National Research Council Research Associate, National Academy of Sciences, Washington, D.C. 20001, USA}
\affiliation{U.S. Naval Research Laboratory, 4555 Overlook Avenue SW, Washington, DC 20375, USA}

\author[0000-0001-8551-2002]{Chin-Ping Hu}
\affiliation{Department of Physics, National Changhua University of Education, Changhua 50007, Taiwan}

\author[0000-0001-7946-1034]{Walter W. Golay}
\affiliation{Center for Astrophysics $|$ Harvard \& Smithsonian, 60 Garden Street, Cambridge, MA 02138-1516, USA}

\author[0000-0002-8532-4025]{Kristen C. Dage}
\affiliation{International Centre for Radio Astronomy Research -- Curtin University, GPO Box U1987, Perth, WA 6845, Australia}

\author[0000-0002-7092-0326]{Richard M. Plotkin}
\affiliation{Department of Physics, University of Nevada, Reno, NV 89557, USA}
\affiliation{Nevada Center for Astrophysics, University of Nevada, Las Vegas, NV 89154, USA}

\author[0000-0003-3906-4354]{Alexandra J. Tetarenko}
\affiliation{Department of Physics and Astronomy, University of Lethbridge, Lethbridge, Alberta T1K 3M4, Canada}

\author[0000-0002-4039-6703]{Evangelia Tremou}
\affiliation{National Radio Astronomy Observatory, Socorro, NM 87801, USA}

\author[0009-0004-4418-0645]{Isabella Molina}
\affiliation{Center for Data Intensive and Time Domain Astronomy, Department of Physics and Astronomy, Michigan State University, East Lansing, MI 48824, USA \\}

\author[0000-0003-0440-7978]{Malu Sudha}
\affiliation{Department of Physics, Wayne State University, Detroit, MI 48201, USA}

\begin{abstract}
Hercules X-1 (Her X-1) is an intermediate mass neutron star X-ray binary showing a super-orbital period in its X-ray light curves, due to its precessing, warped accretion disk. A recent 2018 study revealed Her X-1 to be observable in the radio for the first time. We report our initial results of the radio monitoring campaign of Her X-1 with NRAO's Karl G. Jansky Very Large Array from 2024--2026. The source exhibits radio variability ranging from non-detections ($\leqq$17 $\mu$Jy) up to $\sim$170$\mu$Jy, which is 4 times brighter than originally reported in 2018. We present multiple radio spectral indices and confirm that Her X-1's radio emission is consistent with a compact jet (a flat measurement of $\alpha$ from -0.05 to -0.25). However, we find that Her X-1's radio behavior does not strongly correlate with the X-ray flux states (as revealed by monitoring from the MAXI satellite), as is typically observed in X-ray binaries. We postulate that the precessing, warped accretion disk in Her X-1 may be obscuring any clear connection between the accretion flow and jet outflow.
\end{abstract}


\section{Introduction} \label{sec:intro}
Neutron star X-ray binaries have been found to produce various timing and spectral behaviors depending on their accretion rates and companion \citep{biswajit2017}. In addition to observational changes based on the accretion state, some neutron star X-ray binaries show radiation driven warping and tilting of their accretion disk \citep{Pringle96,Ogilvie01}. As shown in \citet{Ogilvie01}, this causes the X-ray binary system to exhibit superorbital periods, where their periodicity is longer than the measured orbital period of the binary. The precession of the accretion disk can also cause X-ray variability, which can be a direct observable of disk configuration and geometry \citep{Ogilvie01}. Warped accretion disks have been observed in many X-ray binary subclasses from supergiant transients, wind accretion systems, as well as in persistent high and low-mass neutron star X-ray binaries \citep{Kotze12, Corbet13}. Despite theoretical models typically assuming a flat disk in accreting systems, observations show a variety of behaviors with different properties (see \citealt{Thomas22} and \citealt{Townsend20} reviews on warped accretion disks).

Hercules X-1 (Her X-1) is a well studied intermediate mass X-ray binary with a pulsar accretor \citep{Priedhorsky87}. First discovered in 1972 with the Uhuru satellite, the X-ray pulsar has a spin period of 1.24s and an orbital period of 1.7-day \citep{Tananbaum72,Leahy14}. Her X-1's companion, HZ Her is considered to be a late A or early B type star \citep{reynolds1997} with a mass of $\sim2.2 \Msun$ \citep{deeter1981}.  The source is also known to host a strong magnetic field at 4.6 $\times$ 10$^{12}$ G \citep{trumper1978}. Her X-1 exhibits an accretion disk that warps over a 35-day cycle, which causes its observed superorbital period \citep{Scott99}. The system is nearly edge on and has an approximate inclination angle of i $\approx$ 90 deg that causes the central X-ray source to be eclipsed by its companion \citep{Crampton1974}. At the start of the main-high (MH) turn-on state, the outer edge of the disk is cleared from the line of sight and causes a notable increase of X-ray flux from the source \citep{Leahy2010}. At the turn-off MH stage and the short-high (SH) stage, the X-ray flux is observed to steadily decrease as the accretion disk inner edge is hidden  \citep{Scott99}. During low state (LS), the X-ray emission is continuously being blocked by the disk. The main-hard and low states lasts approximately ten days, while the short-hard states occur for five days \citep{Scott99, Igna2011}. 

The source can also enter an extended LS, known as the anomalous low state (ALS). This state can last for several months, where the 35-day superorbital modulation in the X-ray band is almost undetectable. It has been proposed that Her X-1 has two distinct $\approx$35-day periods: the precession of the accretion disk and the free precession of the neutron star spin axis. While these two periods are generally synchronized, they appeared to decouple during the long ALS in 1999 \citep{Staubert09}. The physical origin of an ALS remains uncertain, but it may be due to a change in disk geometry obstructing the line of sight to the source. As a result, a significant decrease in both pulsation and X-ray flux is observed in this state without any observed changes in the accompanying optical or UV flux \citep{Parmar1985, Vrtilek1996, Coburn2000, Staubert2017}. However, a lower flux rate may also contribute to the unique ALS behaviour, as a lower flux rate could allow the magnetosphere to expand and change the accretion torque, potentially leading to NS spin-down \citep{Oosterbroek01}. In fact, Recent Fermi GBM observations have revealed a noticeable spin-down of the NS a few months before the current ALS, confirming the onset of this transition \citep{Malacaria20}.

Early radio studies of Her X-1 failed to detect the source, with a measured 3$\sigma$ upper-limit of 9.0 mJy at 4.76 GHz using the NRAO 300 ft telescope \citep{Coe80}, and a 5$\sigma$ upper-limit of 1.3 mJy at 5.0 GHz using the Jodrell Bank Lovell Observatory \citep{Nelson88}. Her X-1 was first detected in radio in 2013 (38.7 $\pm$ 4.8 $\mu$Jy at 9.0 GHz), where the origin of the radio emission was suggested to be a compact jet \citep{vandenEijnden18a}. The mechanisms behind jet production and launching in neutron stars, and their similarity to black holes, is still an unsolved astrophysical problem. Potential jet launching models for neutron stars rely on the magnetic field anchored in the accretion disk \citep{Blandford82} or the star's magnetic field \citep{parfrey16, das22}, however it is still unclear if which or both play a role. Additionally, models for black hole jet emission \citep{Blandford79} have been successfully applied to neutron star X-ray binary jets to understand the jet emission spectrum \citep{diaztrigo2017}. Further, it has been shown in black hole X-ray binaries that a warped accretion disk may interact with a compact jet (e.g., V404 Cygni; \citealt{millerjones19}), and the potential for this interaction to occur in systems like Her X-1 adds an extra layer of complexity to its observed radio behavior.

Her X-1 is the ideal system to test the interplay between sources with warped accretion disks and radio jets in neutron star X-ray binary systems. In December 2024 - June 2026, we obtained fourteen new radio observations. We paired the radio data with Monitor of All-sky X-ray Image (MAXI)'s all-sky X-ray monitoring capabilities to test the extent to which a warped accretion disk can induce radio variability in observations of the Her X-1 jet. The paper is structured as follows. In Section \ref{sec:observations}, we discuss our new radio observations from the Karl G. Jansky Very Large Array (VLA). In Section \ref{sec:results}, we discuss the radio properties of Her X-1 observed in our data. Finally in Section \ref{sec:conclusion}, we discuss the potential causes of any radio variability observed in Her X-1 and possible future work.

\begin{figure*}
    \centering
    \includegraphics[scale=0.5]{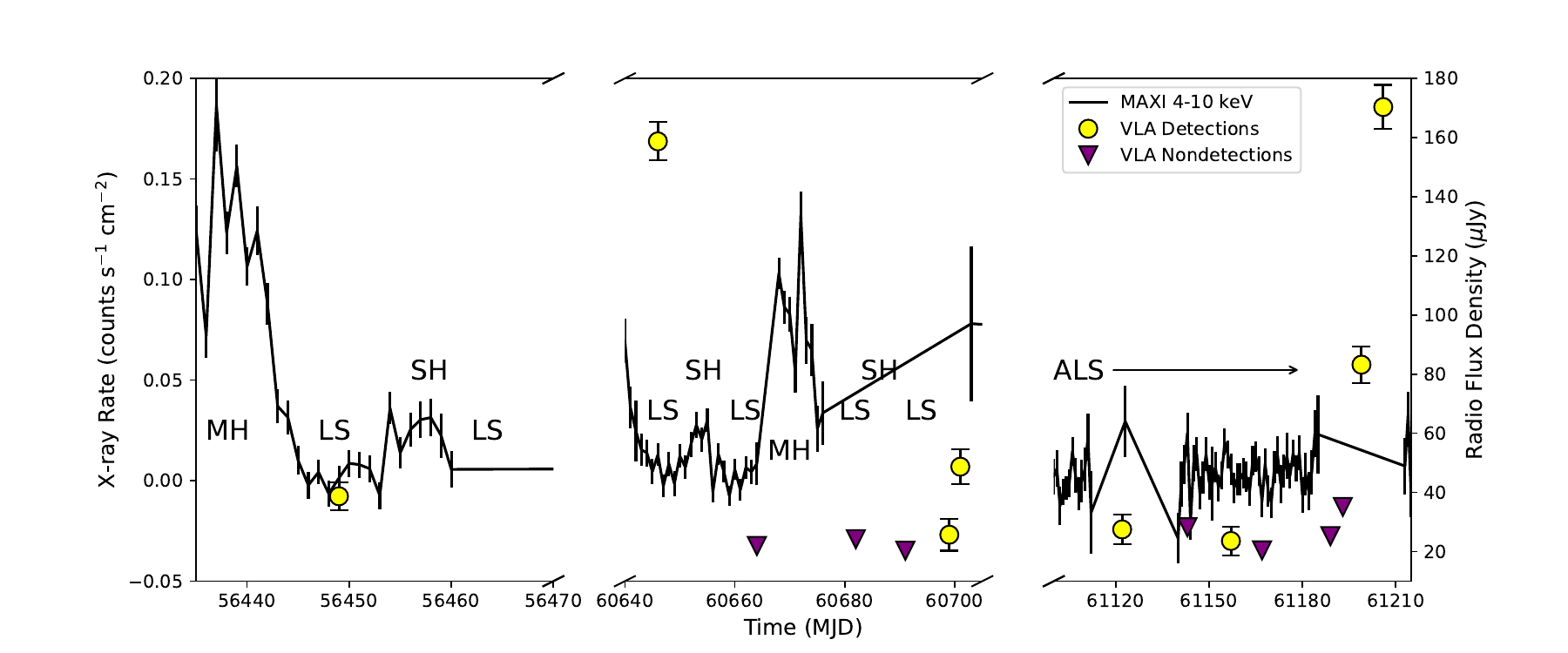}
    \caption{Longterm X-ray and radio lightcurves of Her X-1 (2013 May to 2026 June). X-ray light curves are taken from MAXI (4--10 keV; black) and radio lightcurves (yellow for detections, purple for non-detections) are from all of the VLA observations. Each X-ray flux state is labeled as follows: MH (main-high state), LS (low state), SH (short-high state), and anomalous low state (ALS). Details of the characteristics of each state can be found in Section \ref{sec:intro}.  Her X-1's radio emission does not seem to strongly correlate with its X-ray state transitions.} 
    \label{fig:detectMAXI}
\end{figure*}

\section{Observations} \label{sec:observations}
\subsection{Radio Observations}

Our fourteen radio observations of Her X-1 were taken with the VLA during A configuration from December 2024 -- January 2025 as part of the VLA/24B--265 program (P.I: T. Panurach), and from March 2026 -- June 2026 as part of a follow-up program (VLA/26A--145; P.I: T. Panurach). During the 2024 -- 2025 program, five observations were made using the X-band receiver (8.0 -- 12.0 GHz), and one observation was made using the S-band receiver (2.0 -- 4.0 GHz). In 2026, four observations were made using only X-band and four observations were made using S-band and X-band consecutively. The data were split into two basebands, centered at 2.7 and 3.5 GHz for S-band and 9.0 and 11.0 GHz for X-band. Each observation was 1-hour in length, with about 28/37 min on source (X/S-band) to attain short snapshots on target. 3C286 and 3C147 were used as flux calibrators, and J1721$+$3542 was used as the phase calibrator. 

The data were flagged and calibrated using standard reduction recipes in Common Astronomy Software Applications (\textsc{casa}) ver.6.7.242 \citep{CASA2022}. Observations were imaged using \textsc{casa}'s $\verb|tclean|$ feature, with a Briggs weighting scheme of (robust=1) to prioritize sensitivity. Radio flux density measurements were made using \textsc{casa}'s $\verb|imfit|$ task by fitting a point-source model in the image plane matching the synthesized beam. In the case of non-detections, we report upper limits at the 3$\sigma$ level, where $\sigma$ is defined as the local RMS noise in the respective image.

\subsection{X-ray Observations}
X-ray lightcurves were obtained from the MAXI/GSC all-sky monitor \citep{maxi2009} during our radio monitoring program of Her X-1, with additional pointings gathered during the previous 2013 radio observations \citep{vandenEijnden18}. Additionally, Swift/BAT \citep{Krimm13} data of Her X-1 were also available, however, the majority of our radio epochs does not have any matching observations within ten days and therefore we omit this data from our study. The MAXI/GSC X-ray lightcurves show the typical state changes within the superorbital period (see Figure \ref{fig:detectMAXI}, where the left panel shows the 2013 time period and the middle panel shows the 2024/2025 time period). The X-ray unabsorbed 1--10 keV fluxes were calculated using the \verb|PIMMS| web interface \citep{Mukai1993}, with the MAXI 4--10 keV count rate. We assumed an absorbed power-law model ($\Gamma$ = 1.5) and an hydrogen column density ($N_{H}$) of 1.55$\times$10$^{20}$ cm$^{-2}$ (given by \verb|COLDEN|\footnote{http://cxc.harvard.edu/toolkit/colden.jsp}). There was no MAXI data taken during eight of our fourteen radio observations, therefore we used the closest previous or following measurement instead for comparison (the furthest separation was 15 days apart). For thirteen of our fourteen epochs, Her X-1 was in the low or ALS flux state (indicated by upper-limits in Table \ref{table:table1}). During the period of our radio detections, the calculated unabsorbed X-ray flux was measured to be $\sim$1--18$\times$10$^{-10}$ erg s$^{-1}$ cm$^{-2}$. These measurements are consistent with the previous X-ray flux measurement from \citet{vandenEijnden18} during the 2013 radio detection (9$\times 10^{-11}$ erg s$^{-1}$ cm$^{-2}$ in the 0.5–-10 keV band). All radio detections from \citet{vandenEijnden18} and this program were caught during or near the LS state in Her X-1.

\begin{deluxetable*}{lllll} 
\tabletypesize{\footnotesize}
\tablewidth{0pt} 
\caption{2024 -- 2026 Radio and X-ray Observations of Her X-1.}
\label{table:table1}
\tablehead{Radio Observation Date & Observed Radio Frequency &  Radio Flux & X-ray Observation Date & Unabsorbed X-ray Flux\\ (MJD)  & (GHz) & ($\mu$Jy) & (MJD) & (erg s$^{-1}$ cm$^{-2}$)}
\startdata
02 December 2024 (60646) & 9.0& 158.7 $\pm$ 6.5 & 02 December 2024 (60646) & $<$2.93$\times 10^{-10}$\\
20 December 2024 (60664) & 9.0& $<$21.9 & 20 December 2024 (60664) &$<$1.92$\times 10^{-10}$\\
07 January 2025 (60682) & 9.0 & $<$24.2 & 01 January 2025 (60676) &$<$7.68$\times 10^{-10}$\\
16 January 2025 (60691)& 9.0& $<$20.3 & 01 January 2025 (60676)&$<$7.68$\times 10^{-10}$ \\
24 January 2025 (60699) & 9.0 & 25.7 $\pm$ 5.4 &  28 January 2025 (60703)&$<$1.78$\times 10^{-9}$ \\
26 January 2025 (60701) & 2.7 & 48.7 $\pm$ 6&  28 January 2025 (60703)&1.78$\times 10^{-9}$\\
23 March 2026 (61122)& 9.0 & 27.5 $\pm$ 4.9 & 24 March 2026 (61123) & $<$6.72$\times 10^{-10}$\\
13 April 2026 (61143)& 9.0 & $<$28.2 & 13 April 2026 (61143) & $<$5.41$\times 10^{-10}$\\
27 April 2026 (61157)& 9.0 & 23.6 $\pm$ 4.8 & 27 April 2026 (61157) & $<$1.29$\times 10^{-10}$\\
07 May 2026 (61167) & 9.0 & $<$19.9 & 07 May 2026 (61167) & $<$1.91$\times 10^{-10}$\\
29 May 2026 (61189)& 2.7 & $<$30.2 &25 May 2026 (61185)& $<$5.24$\times 10^{-10}$\\
 & 9.0 & $<$17.4 & &\\
02 June 2026 (61193)& 2.7 & $<$35.1&25 May 2026 (61185)&$<$5.24$\times 10^{-10}$\\
 & 9.0 & $<$29.6 & &\\
08 June 2026 (61199)& 2.7 & 83.2 $\pm$ 6.2&22 June 2026 (61213)&$<$1.65$\times 10^{-10}$\\
 & 9.0 & 72.8 $\pm$ 6.4 & &\\
15 June 2026 (61206) & 2.7 & 170.3 $\pm$ 7.5 &22 June 2026 (61213)& $<$1.65$\times 10^{-10}$\\
& 9.0 & 124.2 $\pm$ 6.7 & & \\
\enddata
\end{deluxetable*}

\section{Results} \label{sec:results}
 In this section, we describe our results from the radio monitoring program. Our radio observations cover the LS and ALS X-ray flux states of the source (see discussion in Section \ref{als}). Her X-1 was detected seven times at the $>5\sigma$ level with a large range of flux densities from 23.6 -- 170.3 $\mu$Jy. The brightest detection occurred on 15 June 2026, while the source was in the ALS. The position of the source we measured to be R.A.: 16$^{h}$:57$^{m}$:49.807$^{s}$ $\pm$ 0.003$^{s}$ and Dec.: 35$^{\circ}$20$^{''}$32.260$^{'}$ $\pm$ 0.0156$^{'}$ from the brightest detection, which is consistent with past work \citep{Skrutskie2006,vandenEijnden18}. Details of the radio flux measurements are presented in Table \ref{table:table1} and Figure \ref{fig:detectMAXI}. 

\subsection{Origin of Her X-1's Radio Emission}\label{sec:spectral}
Radio spectral index measurements can provide insight to the cause of the neutron star's radio emission mechanism \citep{Fender03}. Systems exhibiting steady, compact jets are predicted to show flat to mildly inverted spectral indices ($0 \lesssim \alpha \lesssim +0.5$; \citealt{Blandford79, Fender01a}). Steep (negative) spectral indices ($\alpha \lesssim -0.5$) represent optically thin synchrotron, possibly indicating the launch of discrete jet ejecta, as opposed to a steady, compact jet \citep{MillerJones12}. Limited high quality radio spectral index measurements have been published for neutron star X-ray binary systems, although the available measurements tend to show relatively flat spectral indices \citep{Migliari10, Miller09, TetarenkoA16, Gusinskaia17,vandenEijnden18a}. Further, a few studies have suggested that radio spectral indices may correlate with X-ray accretion state in neutron star X-ray binaries (SAXJ1808.4$-$3658 and IGR J17591$-$2342 \citealt{Tudor17,Gusinskaia20a}).  

Previous radio work on Her X-1 only provided a poorly constrained radio spectral index measurement ($\alpha = -0.70 \pm 5.3$; \citealt{vandenEijnden18}). We only calculated the radio spectral index from our VLA observations which showed significant detections ($>5\sigma$; 02 December 2024, 08 June 2026, and 15 June 2026). To measure the radio spectral indices, we performed a linear least squares fit (in log space) across each band, adopting the best-fit slope as $\alpha$. To estimate uncertainties on $\alpha$, we randomly scattered each flux density according to the measurement error on flux density and re-performed the least squares fit.  We repeated 1000 times, and uncertainties on $\alpha$ were taken as the 16-84 percentiles of the resulting distribution of $\alpha$ values. For the 02 December 2024, we divided the X-band data into four sub-band images: 8.5, 9.5, 10.6, and 11.5 GHz to calculate a spectral index of $\alpha$= - 0.056 $\pm$ 0.30. Flux measurements from 2.7, 3.5, 9.0 and 11.0 GHz images were used for the 08 and 15 June 2026 observations; $\alpha =$ -0.12 $\pm$ 0.07 on 08 June 2026, and $\alpha =$ -0.25 $\pm$ 0.05 on 15 June 2026. All of our calculated radio spectral indices show Her X-1 to have a relatively flat spectrum, consistent with a compact jet.

\begin{figure*}
\centering
\includegraphics[scale=0.5]{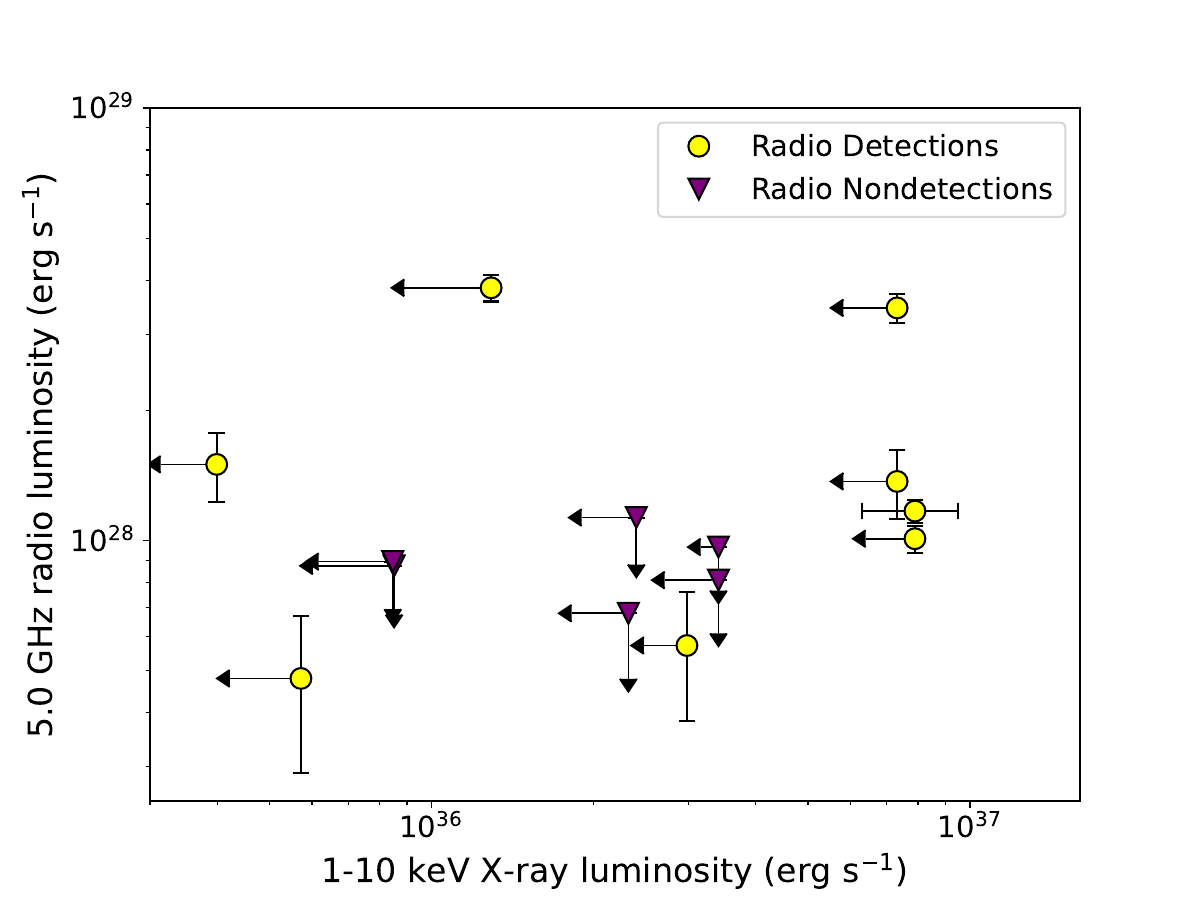} 
\caption{Radio (5.0 GHz) versus X-ray (1--10 keV) luminosity for Her X-1. Epochs with radio detections are represented by the yellow circles, while the purple upside down triangles indicate epochs with radio non-detections (3$\sigma$ radio upper-limits are shown in this case). Markers with a leftward facing arrow represent X-ray observations that were not not significant detected (lower than 3$\sigma$). Here we include both our new VLA radio data as well as the 2013 detection from \citet{vandenEijnden18}. We extrapolated our measured radio flux densities to 5.0 GHz radio luminosity (assuming a flat spectral index) and convert the unabsorbed X-ray flux to 1--10 keV X-ray luminosity using Her X-1's distance of 6.1 kpc \citep{Leahy14}. The radio luminosity of Her X-1 is not clearly correlated with the X-ray luminosity, with the radio emission showing large variations at a narrow range of X-ray luminosities ($\sim 10^{35} - 10^{37}$ erg s$^{-1}$).}
\label{fig:lrlx}
\end{figure*}

Beyond a compact jet, there are other potential sources of radio emission in neutron star X-ray binaries; synchrotron-emitting shocks and propeller-driven winds interacting with the surrounding environment \citep{vandenEijnden18}. However, both mechanisms seem unlikely given that the radius of Her X-1's magnetosphere (R$_{M}$) is smaller than the minimum region to emit shocks (R$_{M} \approx 1.7 \times 10^{4}$ km) during the bright MH flux state and the maximum X-ray luminosity needed for the magnetosphere to create propeller outflows is too high compared to Her X-1's actual, unobscured X-ray luminosity \citep{vandenEijnden18}.

\subsection{Does Radio Emission Correlate with X-ray Emission in Her X-1?}\label{als}
Typical neutron star X-ray binaries have shown radio jet emission that can correlate with X-ray luminosity and accretion states \citep{Migliari06, Tudor17,Gallo18,Panurach21, vandenEijnden21, Crook-Mansour26}. However, Her X-1's high and low flux X-ray states are a geometric effect from it's warped, precessing disk obscuring it's X-ray source. Our VLA radio detections of Her X-1 show no clear correlation with X-ray luminosity (Figure~\ref{fig:lrlx}) or X-ray flux state (Figure~\ref{fig:detectMAXI}). Both the brightest and faintest radio detections occur in the states with the lowest X-ray flux rate, including the LS and current ALS (started MJD 61000, shown in the right panel of Figure~\ref{fig:detectMAXI}).

If the radio-emitting region remains observable even when the central X-ray source is obscured by the disk, then we may not expect to see clear correlations with X-ray behavior, even if the the observed radio emission is determined disk precession/X-ray state changes. Similar radio and X-ray behaviors have been found in the black hole X-ray binary, GRS 1915+105. The X-ray emitting source has been in an obscured state for several years \citep{Negoro18, miller20, Balakrishnan21} due to the alignment of the accretion disk \citep{Gandhi25} and still produces strong radio emission and flares \citep{motta21, Trushkin23, rodriguez25}.  Therefore, to confirm this theory, continued radio monitoring with a higher cadence to search for a 35-day radio modulation (matching the X-ray precession cycle) is needed. If future observations establish a 35-day radio modulation, its phase and amplitude could provide an independent probe of changes in the geometry of the disk and outflow.

\section{Discussion and Summary} \label{sec:conclusion}
In this work, we perform the first radio monitoring campaign of Her X-1 using the VLA. We obtained fourteen new radio observations of Her X-1 and provide multiple, constraining radio spectral index measurements to reveal: (i) The radio emission seen by Her X-1 is likely due to a compact jet given its flat spectral index, and (ii) Her X-1's radio emission does not seem to be correlated with its X-ray emission.  We have for the first time seen a glimpse of Her X-1 dramatic radio behavior. Continued radio monitoring of Her X-1 will allow us see if the radio variability is being driven by the same mechanism which creates the X-ray superorbital period. Future work is currently underway for Her X-1, and will aid in understanding the relationship between the radio emission of neutron stars with warped accretion disks.

\section{Acknowledgments}
We would like to thank Jay Strader, Wasundara Athukoralalage and James Miller-Jones for their discussion and encouragement.

TP performed this research at the U.S. Naval Research Laboratory under the National Research Council Research Associate program. The National Radio Astronomy Observatory are facilities of the U.S. National Science Foundation operated under cooperative agreement by Associated Universities, Inc.

\noindent \textit{Facilities}: VLA (NRAO), MAXI/GSC

\noindent \textit{Software}: Astropy \citep{Robitaille13}, \textsc{CASA} \citep{CASA2022}, \textsc{Heasoft} \citep{HEASARC14} Matplotlib \citep{Hunter07}, NumPy \citep{harris20}, pandas \citep{Mckinney10}, \verb|PIMMS| \citep{Mukai1993}

\bibliography{draft}{}
\bibliographystyle{aasjournal}
\end{document}